\documentclass[aps,prd,twocolumn,superscriptaddress,nofootinbib]{revtex4-2}
\usepackage{amsmath,amssymb,graphicx,url}
\newcommand{\rr}{\raggedright\let\\\tabularnewline\hspace{0pt}}
\begin{document}
\title{Neutron stars or primordial black holes? What the strain data of a sub-solar candidate can decide}
\author{Prashant Thakur}
\email{prashant@yonsei.ac.kr}
\affiliation{Department of Physics, Yonsei University, Seoul 03722, South Korea}
\begin{abstract}
A compact binary lighter than the Sun would point to a new formation channel: its components could be primordial black holes (PBHs) or sub-solar neutron stars (NSs). Tides separate the two, but candidates are found near the detection threshold, in a single realisation of detector noise. We compare NS and PBH binaries by their Bayes factor $\mathcal{B}$, with the NS hypothesis drawn from a nuclear equation-of-state posterior, at an optimal network signal-to-noise ratio of 9 and for components between 0.3 and 1.0\,$M_\odot$. In data without noise every signal up to a chirp mass of 0.425\,$M_\odot$ receives a strong verdict for the true hypothesis. In Gaussian noise $\ln\mathcal{B}$ falls on average and the verdict depends on the realisation, but none of 80 realisations gives a strong verdict for the wrong hypothesis. On the candidate SSM200308 all four verdicts are inconclusive. $\ln\mathcal{B}$ favours PBHs with spins up to 0.9 by about 7, but a consistency test of the evidences leaves the hypotheses unresolved. In a noise test no realisation with a valid result reaches such a preference, but 18 of 50 have no valid result, which leaves its $p$ value between 0.02 and 0.37. We publish the complete analysis of the candidate S251112cm before its strain data are released.
\end{abstract}
\maketitle
\section{Introduction}

A neutron star or black hole lighter than the Sun is not expected from ordinary stellar evolution: stellar-evolution and core-collapse simulations give a minimum neutron-star (NS) mass of about 1.17\,$M_\odot$~\cite{Suwa:2018uni}. A gravitational-wave (GW) detection of a sub-solar compact binary would therefore point to a new formation channel. Its components could be primordial black holes (PBHs) formed in the early Universe, which could make up part of the dark matter~\cite{LIGOScientific:2021job,LVK:2022ydq,Haque:2026yum,Magaraggia:2026jhk}. They could also be sub-solar NSs, born for example from the fragmentation of a gravitationally unstable collapsar disk~\cite{Metzger:2024ujc,Baibhav:2026iny}, although the conditions for this may be met only marginally~\cite{Metzger:2024ujc} and the thermal evolution of the fragments may prevent it~\cite{Cheong:2026ufq}. The two answers carry different consequences: one for the dark-matter content of the Universe, the other for dense matter and stellar collapse. Redshift, masses, spins, eccentricity and tidal deformability can each help to rule out, or support, a primordial origin~\cite{Franciolini:2021xbq}. For sub-solar components the tidal deformability is a direct discriminant, because a black hole has none, while a sub-solar NS is highly deformable.

The question is now concrete. The LIGO--Virgo--KAGRA (LVK) network issued a public alert for the sub-solar-mass candidate S251112cm, with a false-alarm rate of about one per four years~\cite{GraceDB:S251112cm,GCN42690}. Optical and near-infrared follow-up found no likely kilonova~\cite{Vieira:2026eof,Paek:2026kat,Liu:2026hmk,Hall:2026gov,Smith:2026yff}, and the widest coverage excludes both a kilonova and a collapsar supernova in about 80\,\% of the 90\,\% localisation volume~\cite{Smith:2026yff}. One search found a Type IIb supernova, SN~2025adtq, in the localisation, which exploded about two to three days before the event, within the delay expected for the collapsar-disk channel. Its authors find suggestive but inconclusive evidence for that channel~\cite{Hall:2026gov}. A similar association was proposed for the sub-threshold trigger S250818k~\cite{Kasliwal:2025keb} and disputed~\cite{Ackley:2026zlf}. An earlier candidate, SSM200308, was found in the second part of the third observing run with a search signal-to-noise ratio (SNR) of 8.9 and a false-alarm rate of 0.2 per year~\cite{LVK:2022ydq,Prunier:2023uoo}. The searches of the first two parts of the fourth run found no significant candidate~\cite{LIGOScientific:2026wxz,LIGOScientific:2026kef}, including a search whose templates include tides up to $\Lambda\approx7\times10^5$~\cite{Kacanja:2026nwi}.

The tidal deformability $\Lambda$ of an NS grows steeply as its mass falls. For the nucleonic equation-of-state (EOS) posterior used in this paper, $\Lambda$ lies between 307 and 548 at 1.4\,$M_\odot$ and between $4.9\times10^5$ and $1.2\times10^6$ at 0.3\,$M_\odot$ (5th to 95th percentiles). In a light NS binary the tides therefore change the phase of the signal strongly, and the inspiral ends early, when the lighter star fills its Roche lobe~\cite{Crescimbeni:2024cwh,Crescimbeni:2024qrq}. Earlier studies used this signature to forecast how well NSs and PBHs can be told apart. With free tidal parameters, Fisher-matrix forecasts, checked against Bayesian inference on simulated signals without noise, show that the fourth observing run (O4) could exclude NS tides at about $3\sigma$ for PBH binaries like SSM200308~\cite{Crescimbeni:2024cwh,Crescimbeni:2025mrx}. With the tides fixed by an EOS posterior, a Bayesian classification of simulated signals without noise, with components of 0.8--1.2\,$M_\odot$, identifies a sub-solar NS or black hole with odds of about 100:1 at an SNR of about 20~\cite{Golomb:2024mmt}. Next-generation detectors would separate NS binaries from light black-hole binaries in the late inspiral and after the merger~\cite{Bhattacharya:2025xko}, and would tell PBHs of up to about 2\,$M_\odot$ from NSs by their missing tides out to a redshift of about 0.2~\cite{Begnoni:2025aqc}; for sub-solar binaries, higher-order tidal effects may matter even in current detectors~\cite{Valletta:2026loz}. For SSM200308 itself, a Bayesian analysis of the public data found that an NS model whose spin-induced quadrupoles follow the universal Love--Q relations~\cite{Yagi:2013awa} is disfavoured against a precessing black-hole model, with a Bayes factor of $\log_{10}\mathcal{B}=-2.68$. An NS model with black-hole-like quadrupoles fits as well as the black hole ($\log_{10}\mathcal{B}=0.22$), but only with rapidly spinning components, which old NSs are not expected to have. The authors concluded that the sensitivity of the third observing run was insufficient to distinguish the models confidently~\cite{Crescimbeni:2024qrq}.

These studies leave open the question that matters for a real candidate: how reliable is the tidal decision between an NS and a PBH when it must be made near the detection threshold, from a single realisation of the detector noise? Candidates are found near an SNR of 9, as SSM200308 was, while the tidal studies above mostly work at SNRs of 12 and more~\cite{Crescimbeni:2024cwh,Golomb:2024mmt,Crescimbeni:2024qrq}, in data without noise~\cite{Crescimbeni:2024cwh,Golomb:2024mmt}. Parameter estimation without tides has covered several sub-solar binaries at such SNRs~\cite{Wolfe:2023yuu}, but tidal tests near the threshold have been applied only to single configurations, an SSM200308-like binary in data without noise~\cite{Crescimbeni:2024cwh} and the event itself~\cite{Crescimbeni:2024qrq}. Noise matters there. For heavier binaries, the Bayes factor between NS and black-hole models varies from one noise realisation to the next~\cite{Coupechoux:2021bla}, with a standard deviation of about 2 in $\ln\mathcal{B}$ at $\ln\mathcal{B}\approx5$ when the sampler settings are also varied~\cite{Brown:2021seh}. Near a decision boundary such variations can change the verdict, as Ref.~\cite{Crescimbeni:2024cwh} anticipates for borderline cases. So far, an ensemble of EOSs has been built into the NS hypothesis only for components of 0.8\,$M_\odot$ and more~\cite{Golomb:2024mmt,Brown:2021seh,Magnall:2025zhm,Wouters:2025csq}, and lighter components have been tested only with single EOSs, at SNRs of 25 and 44~\cite{Crescimbeni:2024qrq}. The parameter estimation of the O4 sub-solar triggers, which tests the recovery of signals in detector noise, ignores tides~\cite{Christensen:2026qfx,Guanga:2026adb}.

This paper answers that question for the tidal test, applies the test to SSM200308 and fixes its analysis of S251112cm before the data are released. To our knowledge, it gives the first Bayesian comparison of NS and PBH binaries with an EOS posterior at an SNR of 9 and for components as light as 0.3\,$M_\odot$. It maps the Bayes factors without noise for ten binaries with components between 0.3 and 1.0\,$M_\odot$, for NS signals from soft, median and stiff EOSs and for PBH signals, and for five of these binaries it repeats the median-EOS NS signal and the PBH signal in eight realisations of Gaussian noise each, giving the fractions of realisations with $\ln\mathcal{B}>3$ and with $\ln\mathcal{B}<0$. The NS hypothesis samples the EOS posterior directly: each sampled EOS fixes the tidal deformabilities and radii of both stars, and with them the tidal phase, the end of the signal at Roche-lobe overflow or contact, and the spin-induced quadrupoles through the quadrupole--Love relation. We then apply the same test to SSM200308, with the calibration uncertainty sampled and repeated runs, and report the weaker of the verdicts with and without the glitch gates, which must favour the same hypothesis. Earlier analyses found a high effective spin for this event~\cite{Prunier:2023uoo,Crescimbeni:2024qrq}. To our knowledge, we give the first test of how often Gaussian noise and real detector noise from around the event, added to a slowly spinning black-hole signal, produce a preference for high spins at least as strong as the one in the event data. Finally, we fix the complete analysis of S251112cm and publish it with its code before its strain data are scheduled for release on 16 December 2026~\cite{LVK:M2300059}, so that no choice in it can be made after the data are seen.

The paper is organized as follows. In Sec.~II we describe the method: the EOS posterior, the two hypotheses and the waveform model, the data, likelihood and priors, the decision rule, and the three analyses, including the analysis of S251112cm fixed before its data are released. In Sec.~III we give the decision map at the detection threshold and measure how often detector noise changes the verdict. In Sec.~IV we analyse SSM200308 and test whether noise alone can produce its preference for high spins. In Sec.~V we discuss what a single verdict at the threshold can establish, compare our results with earlier forecasts and show how much the modelling of the end of the signal matters, and in Sec.~VI we conclude. The Appendix gives the S251112cm analysis step by step.

\setcounter{section}{1}
\section{Method}

\subsection{Nuclear equation of state}

The NS hypothesis takes its EOS from 2000 samples of a nuclear-physics posterior, drawn with replacement according to their posterior weights, of the seven-parameter relativistic mean-field model with density-dependent couplings of Ref.~\cite{Thakur:2026smp} for matter made of nucleons only. The posterior is conditioned on nuclear-matter data, a smooth lower bound of 2\,$M_\odot$ on the maximum mass, GW170817, perturbative QCD and the four mass-radius measurements of the Neutron star Interior Composition Explorer (NICER) of PSR J0030+0451~\cite{Miller:2019cac}, PSR J0740+6620~\cite{Dittmann:2024mbo}, PSR J0437$-$4715~\cite{Choudhury:2024xbk} and PSR J1614$-$2230~\cite{Mauviard:2026gzc}. A verdict on the NS hypothesis therefore tests whether the masses and tidal deformabilities in the data are consistent with the expectations of this nucleonic EOS model~\cite{Golomb:2024mmt}. Each sample is joined to the unified SLy4 crust~\cite{Douchin:2001sv} at a density of 0.08\,fm$^{-3}$, which makes it a non-unified EOS~\cite{Fortin:2016hny}. For 148 samples the core is unstable at that density, because its pressure or its pressure gradient is not positive there, so they are left out. The remaining 1852 samples contain 1610 distinct EOSs, and a sample that occurs more than once carries correspondingly more posterior weight. For each EOS we tabulate the tidal deformability $\Lambda(m)$ and the radius $R(m)$ from the Tolman--Oppenheimer--Volkoff and tidal equations, from the low-mass end of the stable branch to the maximum mass. This table is public with the code. Joining crust and core at another density between 0.06 and 0.10\,fm$^{-3}$, or by a cubic interpolation of the pressure against the chemical potential, changes $\Lambda$ by at most 7.8\,\% at 0.3\,$M_\odot$ and 2.2\,\% at 0.5\,$M_\odot$. The two unit-conversion constants of the structure code agree only to $6.5\times10^{-4}$; exact values would change $\Lambda$ by less than 0.2\,\% for the median EOS. The linear interpolation of $\ln\Lambda$ between grid points changes $\Lambda$ by at most 0.061\,\% between 0.3 and 1.4\,$M_\odot$. Below 0.10\,$M_\odot$ the interpolation is poor, but most such stars end their signals below 25\,Hz, and for 200 random stars between 0.075 and 0.10\,$M_\odot$ the log-likelihood of a signal with an SNR of 9 changes by at most 0.005.

The injected NSs follow the median EOS, the sample at the median of $\Lambda(0.5\,M_\odot)$, with $\Lambda(0.5\,M_\odot)=75155$ and $R(0.3\,M_\odot)=12.43$\,km. The EOSs at the 5th and 95th percentiles of $\Lambda(0.5\,M_\odot)$, with values 53904 and 111084, serve as soft and stiff examples. To compare EOSs of almost the same $\Lambda(0.5\,M_\odot)$ but different radii, we also inject two EOSs whose $\Lambda(0.5\,M_\odot)$ lies within 2\,\% of the median. Of the 142 samples in that range, which hold 126 distinct EOSs, we take those with the largest and the smallest radii, judged by the sum of their percentile ranks of $R$ at 0.3, 0.5, 0.7 and 1.0\,$M_\odot$ among these samples. They have $\Lambda(0.5\,M_\odot)=76321$ and 73870 and $R(0.3\,M_\odot)=13.49$ and 12.51\,km.

\subsection{Hypotheses and waveform model}

We model the inspiral with the TaylorF2 approximant of LALSimulation 6.2.1, with the point-particle phase to 3.5 post-Newtonian (PN) order, aligned spins, the default tidal phase and a reference frequency at the lower end of the band, which is adiabatic and includes the tidal terms up to 7PN order. We test the dynamical tide of the fundamental mode by injecting the median-EOS NS signals of the five noise-map binaries, in zero-noise data, with the dynamical tidal phase of Ref.~\cite{Schmidt:2019wrl} and recovering them with both hypotheses, and give its effect in Sec.~V. Apart from the spin bounds of Table~\ref{tab:hyp}, the two hypotheses differ only in what the bodies are made of. In the NS hypothesis the tidal deformabilities are not free parameters. A sampled index selects one of the EOSs of Sec.~II~A, which fixes $\Lambda(m)$ and $R(m)$ of each star, and masses that the selected EOS cannot reach have zero prior probability, with the prior renormalised accordingly. In the event analyses, $\Lambda$, $R$ and the end of the signal are evaluated at the source-frame masses, with the redshift obtained from the luminosity distance in the Planck15 cosmology~\cite{Planck:2015fie}. Each star carries the quadrupole moment induced by its spin, $Q_i=-\kappa_i\chi_i^2m_i^3$ in units with $G=c=1$, where $\chi_i$ is its dimensionless spin, with the coefficient $\kappa(\Lambda)$ of the universal quadrupole--Love relation~\cite{Yagi:2013awa}, in the fit of Ref.~\cite{Yagi:2016bkt} that LALSimulation implements, passed to the waveform code explicitly. This relation holds for slowly rotating stars, and the waveform carries no higher spin-induced moment. The fit was made for stars above 1\,$M_\odot$, so at sub-solar masses it is an extrapolation. A direct calculation with the Hartle--Thorne equations~\cite{Hartle:1967he,Hartle:1968si} for the five injected EOSs agrees with it within 1\,\% between 0.4 and 1.4\,$M_\odot$, but below 0.4\,$M_\odot$ the fit increasingly overestimates $\kappa$, by up to 4.5\,\% at 0.3\,$M_\odot$, 26\,\% at 0.2\,$M_\odot$ and a factor of 2.3 at 0.12\,$M_\odot$. As a function of $\Lambda$, the ratio of the Hartle--Thorne value to the fit is nearly the same for the five EOSs, within 0.04 up to $\Lambda=10^8$, which covers stars above about 0.12\,$M_\odot$. We evaluate the effect by reweighting the NS posterior samples with $\kappa$ multiplied by the mean of this ratio at the $\Lambda$ of each star, and give the change of $\ln\mathcal{B}$ in Secs.~IV and~V. On the event data, this reweighting is one of the checks of a verdict (Sec.~II~D). The NS signal ends when the lighter star fills its Roche lobe~\cite{Eggleton:1983rx} or when the two stars touch, whichever comes first, at the Keplerian GW frequency of that separation $a$, $f_\mathrm{cut}=(1/\pi)\sqrt{GM/a^3}$, which in the event analyses is computed in the source frame and then redshifted to the detector frame. In the PBH hypothesis the bodies have $\Lambda=0$ and $\kappa=1$, and the signal ends at the GW frequency of the innermost stable circular orbit (ISCO) of the total mass $M$, $f_\mathrm{ISCO}=c^3/(6^{3/2}\pi GM)$. Both ends are modelled by multiplying the waveform by $T(f)=[1+\exp\{(f-f_\mathrm{end})/(0.01f_\mathrm{end})\}]^{-1}$, the form of Ref.~\cite{Crescimbeni:2024cwh}, with a width of about 2\,\% of the end frequency $f_\mathrm{end}$. For the median EOS the NS signal ends at 640\,Hz for 0.7\,+\,0.5\,$M_\odot$ and at 460\,Hz for 0.5\,+\,0.3\,$M_\odot$, inside the sensitive band. For the injected binaries and over the prior of SSM200308, $f_\mathrm{ISCO}$ lies above 2.5\,kHz, so the PBH signal fills the analysed band, while over the chirp-mass range of the S251112cm analysis it can fall to about 1.2\,kHz, inside the band. On the data of SSM200308 we also reweight the posterior samples of the NS hypothesis~\cite{Payne:2019wmy} with $f_\mathrm{end}$ multiplied by 0.8 and by 1.2, with $0.05f_\mathrm{end}$ in place of $0.01f_\mathrm{end}$ in $T(f)$, which widens the taper to about 10\,\% of $f_\mathrm{end}$, and with the tidal phase truncated at 6PN order, and the posterior samples of both hypotheses with the analysed band ending at 1024\,Hz. These changes are also checks of a verdict (Sec.~II~D). Both hypotheses allow aligned spins with $|\chi_i|\le0.05$ unless stated otherwise, so that only matter effects separate them, namely the tidal deformability, the spin-induced quadrupole moment and the frequency at which the signal ends. This bound covers PBHs formed in the standard radiation-dominated scenario, which are born with spins at the percent level~\cite{DeLuca:2019buf,Mirbabayi:2019uph} and stay nearly non-spinning below about 30\,$M_\odot$~\cite{DeLuca:2020bjf}. The spins of sub-solar NSs are unknown, so we also analyse NSs with $|\chi_i|\le0.5$.

\begin{table*}[!tp]
\caption{The two hypotheses (upper part) and the comparisons made on SSM200308 (lower part). For S251112cm, whose data become public on 16 December 2026, the settings are fixed in advance. On SSM200308 the NS hypothesis is also analysed with $|\chi_i|\le0.05$, for the consistency test of Sec.~II~D.}
\label{tab:hyp}
\begin{ruledtabular}
\begin{tabular}{lll}
 & NS hypothesis & PBH hypothesis \\ \hline
Tidal deformability $\Lambda$ & from the sampled EOS & 0 \\
Spin-induced quadrupole $\kappa$ & $\kappa(\Lambda)$ & 1 \\
End of the signal & Roche lobe or contact & ISCO \\
Spin bound $|\chi_i|\le$, simulations & 0.05; 0.5 for the median-EOS signal & 0.05 \\
Spin bound $|\chi_i|\le$, SSM200308 & 0.7 & 0.05 and 0.9 \\
Spin bound $|\chi_i|\le$, S251112cm (fixed in advance) & 0.05 and 0.5 & 0.05 and 0.9 \\
\hline
\multicolumn{3}{l}{\emph{Comparisons on SSM200308 (each hypothesis with two seeds, up to four by Sec.~II~D, with and without the glitch gates)}} \\
NS or PBH & \multicolumn{2}{p{0.58\textwidth}}{NS ($|\chi_i|\le0.7$) against PBH ($|\chi_i|\le0.05$): tides and spin together} \\
NS or PBH, equal spin freedom & \multicolumn{2}{p{0.58\textwidth}}{NS ($|\chi_i|\le0.7$) against PBH ($|\chi_i|\le0.9$), cross-checked against PBH ($|\chi_i|\le0.7$): the tides alone} \\
Spin test & \multicolumn{2}{p{0.58\textwidth}}{PBH ($|\chi_i|\le0.9$) against PBH ($|\chi_i|\le0.05$) and against NS ($|\chi_i|\le0.7$): whether high spins are strongly preferred; significance of the first from the noise test} \\
\end{tabular}
\end{ruledtabular}
\end{table*}

\subsection{Data, likelihood and priors}

Tables~\ref{tab:set} and~\ref{tab:pri} summarise the settings and priors of the three analyses. The simulations inject non-spinning signals into simulated data of the two LIGO detectors and Virgo, with the LIGO and Virgo O4 high-sensitivity noise curves of Ref.~\cite{LIGO-T2000012}, at a fixed sky position (right ascension 4.0143\,rad, declination 1.0136\,rad), with inclination $\theta_{JN}=0.4$, polarisation angle $\psi=0.6$, reference phase 1.0\,rad and GPS time 1446995943.36. The distance is chosen so that the optimal network SNR, the square root of the sum over the detectors of the noise-weighted inner product of the signal with itself, is 9. The injection study works at zero redshift, so detector-frame and source-frame masses coincide, and $\Lambda$ is evaluated at the same masses in injection and recovery. The data are sampled at 4096\,Hz, and the segment duration is the smallest power of two that exceeds $1.15\,\tau+4$\,s, where $\tau$ is the TaylorF2 chirp time from 25\,Hz at the highest available PN order, multiplied by a safety factor of 1.1. The decision map (Table~IV) uses zero-noise data. To measure the effect of detector noise we repeat the analysis in 8 realisations of Gaussian noise drawn from the same spectra, for five binaries, the noise maps (Sec.~II~E). Every binary and signal type has its own realisations, and both hypotheses analyse the same realisation. We compute the evidences with bilby~\cite{Ashton:2018jfp} on its multibanded likelihood~\cite{Morisaki:2021ngj}, marginalised over distance and phase, with the sky position fixed at the injected one. Its log-likelihood differs from that on the full frequency grid by at most 0.0041 at points drawn from the prior and near the injected signal in 244 simulated configurations, including NS signals that end inside the band. The noise maps use the faster relative-binning likelihood~\cite{Zackay:2018qdy,Krishna:2023bug}, with the same marginalisations. In all 180 configurations of the noise maps, at the settings of the runs, its log-likelihood differs from the multibanded one by at most 0.09 at the same kind of points, and from that on the full grid by at most 0.09 at a subset of them. We also reweight the posterior samples of every noise-map run to the multibanded likelihood~\cite{Payne:2019wmy} and keep a run only if its evidence changes by at most 0.1 and the effective sample size is at least 100; a run that fails is replaced by a run of the same hypothesis on the same data with the multibanded likelihood.

All priors other than those on the tides and spins are the same in the two hypotheses, except that in the NS hypothesis each mass must be allowed by the selected EOS. The prior is uniform in the component masses, the luminosity distance is uniform in comoving volume and source-frame time in the Planck15 cosmology~\cite{Planck:2015fie}, and the orientation is isotropic. The aligned spin of each component follows the projection of an isotropic spin with a magnitude uniform in $[0,a_\mathrm{max}]$ onto the orbital angular momentum, whose density on $[-a_\mathrm{max},a_\mathrm{max}]$ is $\ln(a_\mathrm{max}/|\chi|)/(2a_\mathrm{max})$. The EOS index is uniform over the 1852 samples, so that each distinct EOS carries its posterior weight. The sampler draws it as a continuous number between 0 and 1852 and rounds it down to a sample, and the samples are ordered by $\Lambda(0.5\,M_\odot)$, so that neighbouring indices give similar signals. We compute the evidence $Z$ of each hypothesis, the likelihood integrated over its prior, with the nested sampler dynesty 3.1.0~\cite{Speagle:2019ivv} in bilby 2.8.1, with 1000 live points, the acceptance-walk method with on average 60 accepted steps per new point, and a stopping criterion of 0.1 in $\ln Z$, with a fixed random seed for every run. After the initial draws from the prior, each new live point is found by a Markov-chain random walk that evolves an existing live point~\cite{Speagle:2019ivv}, and a walk that accepts no step returns a random point from the prior~\cite{Romero-Shaw:2020owr}. We allow walks of up to 500000 steps and record every walk. In 99 of the 122 runs of the decision map the limit is 5000 steps, the default of bilby. For these runs the walk test is replaced by a check of their saved sampler states: the walk length that the sampler asks for must lie below this limit and enough steps must be accepted; runs that fail are repeated with the limit of 500000. A run is not used, and is repeated with a new seed, if more than 1\,\% of its walks accept no step, if more than 1\,\% of them reach this limit with fewer than 60 accepted steps, or if the 10th percentile of the accepted steps in the second half of the run is below 30. The complete walk test is part of the public code. The Bayes factor of NSs over PBHs is $\ln\mathcal{B}=\ln Z_\mathrm{NS}-\ln Z_\mathrm{PBH}$, so positive values favour NSs. In the simulations we quote that of the true hypothesis over the other one; in the spin tests of Secs.~II~F and II~G it is that of PBHs with $|\chi_i|\le0.9$ over the hypothesis they are compared with. Its error combines the two evidence errors quoted by the sampler in quadrature.

\begin{table*}[!tp]
\caption{Data and analysis settings. For S251112cm, whose data become public on 16 December 2026, the settings are fixed in advance. H1, L1 and V1 are the LIGO Hanford, LIGO Livingston and Virgo detectors; KAGRA data are not used. For S251112cm only detectors whose data pass the DATA and CBC\_CAT1 checks are used, and data that fail the CBC\_CAT2 check are gated in every run. On the event data each hypothesis is run with two seeds with the glitch gates and two seeds without them, or only without them if no glitch is found (Sec.~II~G and the Appendix).}
\label{tab:set}
\begin{ruledtabular}
\begin{tabular}{lp{0.25\textwidth}p{0.25\textwidth}p{0.17\textwidth}}
 & Simulations & SSM200308 & S251112cm \\ \hline
Detectors & H1, L1, V1 & H1, L1, V1 & H1, L1, V1 \\
Data & simulated, O4 curves & O3b, 4 kHz & O4c, 4 kHz \\
Band & 25--2048\,Hz & 25--1600\,Hz & 40--1600\,Hz, then 25--1600\,Hz \\
Segment & 512--2048\,s & 1024\,s & 64--4096\,s \\
Glitch gates & none & 3 & as found \\
Marginalised over & distance, phase & phase; distance and phase in the noise test & phase \\
Calibration & none & sampled; not in the noise test & sampled \\
Likelihood & \raggedright\let\\\tabularnewline multibanded; relative binning for the noise maps & \raggedright\let\\\tabularnewline multibanded; relative binning in the noise test & multibanded \\
Sampler & dynesty & dynesty & dynesty \\
Live points of dynesty & 1000 & 1000; 250 in the noise test & 500, then 1000 \\
Seeds per hypothesis and gate setting & 1 & 2, up to 4 (Sec.~II~D) & 2, up to 4 (Sec.~II~D) \\
\end{tabular}
\end{ruledtabular}
\end{table*}

\begin{table*}[!tp]
\caption{Priors. For S251112cm, whose data become public on 16 December 2026, the settings are fixed in advance. Masses are detector-frame masses. Apart from the tides, the spin bounds and the EOS mass limits of the NS hypothesis, the priors are the same in the two hypotheses. Marginalised parameters are integrated over in the likelihood, and fixed ones are set to their injected values. $D_\mathrm{max}$ is the distance bound of the S251112cm analysis, defined in the Appendix; its first stage uses 5--300\,Mpc.}
\label{tab:pri}
\begin{ruledtabular}
\begin{tabular}{lllll}
Parameter & Prior & Simulations & SSM200308 & S251112cm \\ \hline
Chirp mass ($M_\odot$) & uniform in $m_1$, $m_2$ & injected $\pm\,0.2$\,\% & 0.349--0.357 & 0.1--0.9 \\
Mass ratio $m_2/m_1$ & uniform in $m_1$, $m_2$ & 0.2--1 & 0.125--1 & 0.125--1 \\
Spins $\chi_1$, $\chi_2$ & aligned component of isotropic spins & Table~\ref{tab:hyp} & Table~\ref{tab:hyp} & Table~\ref{tab:hyp} \\
Distance (Mpc) & uniform in comoving volume and source-frame time & 10--1000, marginalised & 5--300 & 5--$D_\mathrm{max}$ \\
Coalescence time (s) & uniform & injected $\pm\,0.1$ & trigger $\pm\,0.1$ & trigger $\pm\,0.1$ \\
Right ascension & uniform & fixed & 0--$2\pi$ & 0--$2\pi$ \\
Declination & cosine & fixed & $-\pi/2$--$\pi/2$ & $-\pi/2$--$\pi/2$ \\
Inclination $\theta_{JN}$ & sine & 0--$\pi$ & 0--$\pi$ & 0--$\pi$ \\
Polarisation $\psi$ & uniform & 0--$\pi$ & 0--$\pi$ & 0--$\pi$ \\
Phase & uniform & marginalised & marginalised & marginalised \\
EOS index (NS) & uniform & 1852 samples & 1852 samples & 1852 samples \\
Calibration & Gaussian & none & 60 parameters & 60 parameters \\
\end{tabular}
\end{ruledtabular}
\end{table*}

\subsection{Decision rule}

We read Bayes factors on the scale of Ref.~\cite{Kass:1995loi}, on which $\ln\mathcal{B}>3$ is strong evidence. For equal prior odds of the two hypotheses, this corresponds to posterior odds of about 20 to 1. A verdict also takes the error of $\ln\mathcal{B}$ into account, that of Sec.~II~C in the simulations and, for event data, the errors of the two hypothesis evidences defined below, added in quadrature. It is strong for one hypothesis only if $\ln\mathcal{B}$ lies beyond 3 on that side by more than twice its error. It is marginal if $+3$ or $-3$ lies within twice the error of $\ln\mathcal{B}$, and inconclusive otherwise. A verdict is also inconclusive, whatever its $\ln\mathcal{B}$, if a hypothesis it uses is unresolved or a check fails, as described below. In the simulations we report $\ln\mathcal{B}$ (Table~IV) with the verdict it gives and, in noise, the fractions of realisations with $\ln\mathcal{B}>3$ and with $\ln\mathcal{B}<0$ (Table~V) and the number of strong verdicts.

Every hypothesis on the event data is analysed with two random seeds, apart from the S251112cm check with twice the distance bound (Appendix) and the NS hypothesis with $|\chi_i|\le0.05$ on SSM200308, which serves only the consistency test and starts with one run on the gated data. A run that fails the walk test of Sec.~II~C is replaced by a run with a new seed. The evidence of a hypothesis is the mean of the evidences of its runs. Its error is the largest of three estimates: the dynesty errors of its runs propagated to the mean evidence, the relative standard error of the mean evidence and the standard error of the mean log-evidence. The runs of a hypothesis must agree within their errors by a chi-square test at the 1\,\% level, and if they scatter more than their errors allow, the error is enlarged accordingly~\cite{ParticleDataGroup:2024cfk}. A hypothesis is unresolved if the largest log-likelihood among the posterior samples of one run lies more than 1 below that of the best run and the samples of the best run above that value carry at least 10\,\% of its posterior weight (the weight condition), or if its runs do not agree. With more than two runs, it is also unresolved if one run carries more than half of the summed evidence. Leaving out a region with less than 10\,\% of the posterior weight lowers the log-evidence by less than 0.11. As a further consistency test, the evidence with the narrow spin prior must agree with the value obtained by reweighting the samples of the run with the wide spin prior~\cite{Thrane:2018qnx}. The test uses all pairs of runs of an event whose reweighted samples have an effective size of at least 100. Every hypothesis in these pairs is unresolved if the chi-square of their differences, in units of their errors, has a $p$ value below 0.01, if the mean of these normalised differences lies more than three standard errors from zero, or if the mean difference exceeds 0.1 by more than twice its error. A pair beyond the 5\,\% family-wise (\v{S}id\'ak) threshold makes its own two hypotheses unresolved. The evidences rest on the walk test and on the agreement of the repeated runs if no pair reaches this effective size or no narrow-prior run exists (on SSM200308, NSs without the gates). The complete checks are part of the public code. An unresolved hypothesis receives further seeds once, up to four runs. If it then stays unresolved, every verdict that uses it is inconclusive, and no further runs are made. A marginal verdict likewise receives two more seeds per hypothesis and is reported as marginal if it remains so. The verdicts with and without the gates that remove detector glitches are compared in the same way as these checks, and two marginal verdicts favour the same hypothesis only if their values of $\ln\mathcal{B}$ have the same sign. The weight condition was added after the first SSM200308 runs had been analysed, in which one run found its best fit in a region holding a negligible share of the posterior weight. For SSM200308 we therefore also report which hypotheses would be unresolved without it. The comparisons made for each event are given in Secs.~II~F and II~G.

On the event data, every verdict also depends on several checks. Three kinds of check reweight the posterior samples of the runs~\cite{Payne:2019wmy}: the spin-induced quadrupole (Sec.~II~B), the end of the NS signal, its tidal phase and the upper end of the band (Sec.~II~B) and the PSDs rescaled to the analysed segment (Sec.~II~F). A further check compares the result with PBHs with $|\chi_i|\le0.7$ (Sec.~II~F). A reweighting check counts only if its effective sample size is at least 100, no sample carries 5\,\% or more of the weight, and the two halves of its samples give values that agree within 0.05~\cite{Payne:2019wmy}. If it does not, the runs are repeated with the change. If a check weakens a verdict, for example from strong to marginal, we report the weaker verdict. A verdict is inconclusive if a check favours the other hypothesis, if a check is missing or not valid, or if a run it uses has not passed the test of its fast likelihood against the full frequency grid (Sec.~II~F). The complete conditions are part of the public code.

\subsection{Simulations}

The decision map (Table~IV) covers ten binaries with component masses 0.4\,+\,0.3, 0.4\,+\,0.4, 0.5\,+\,0.3, 0.5\,+\,0.5, 0.6\,+\,0.4, 0.6\,+\,0.6, 0.7\,+\,0.5, 0.8\,+\,0.4, 0.8\,+\,0.8 and 1.0\,+\,0.7\,$M_\odot$. For each binary we inject NS signals with the soft, median and stiff EOSs of Sec.~II~A and a non-spinning PBH signal, and recover each signal with both hypotheses, with $|\chi_i|\le0.05$. The median-EOS signal is also recovered with NSs with $|\chi_i|\le0.5$ and compared with the PBH hypothesis with $|\chi_i|\le0.05$. For all binaries except 0.5\,+\,0.3 and 0.7\,+\,0.5\,$M_\odot$ we add the two EOSs whose $\Lambda(0.5\,M_\odot)$ lies within 2\,\% of the median. The noise maps (Table~V) repeat the binaries 0.5\,+\,0.3, 0.5\,+\,0.5, 0.8\,+\,0.4, 0.7\,+\,0.5 and 0.6\,+\,0.6\,$M_\odot$ for the median-EOS NS signal and the PBH signal. For each of them we give the median of $\ln\mathcal{B}$ and its 16th to 84th percentile range, the fractions of realisations with $\ln\mathcal{B}>3$ and with $\ln\mathcal{B}<0$, with their two-sided 95\,\% Clopper--Pearson intervals~\cite{Clopper:1934sws}, the number of realisations below the zero-noise value, and the mean shift of $\ln\mathcal{B}$ from its zero-noise value, computed with the same likelihood, whose error includes the dynesty error of the zero-noise value. The zero-noise log-evidences of each signal and hypothesis must agree with those of the decision map: each within three times the combined error, and their mean difference within three standard errors of zero. For each parameter of the signal (chirp mass, mass ratio, spins, inclination, polarisation angle and coalescence time) we count how often the injected value lies inside the 90\,\% highest-posterior-density credible interval of the recovery by the true hypothesis~\cite{LIGOScientific:2025zdk}. The interval is found on one half of the posterior samples and read off on the other half. A recovery that favours noise counts as a miss. For the decision map and for the noise maps, this fraction is compared with 0.90 by a two-sided binomial test, which a parameter passes at a $p$ value of at least 0.01. Ref.~\cite{Romero-Shaw:2020owr} tests the same coverage for signals drawn from the prior, for which the expected fraction is 0.90; for fixed signals, as here, it can differ. The two hypotheses may predict different fractions of detectable signals. When the prior odds are set before detection, as in our decision rule, these fractions cancel in the posterior odds~\cite{Thrane:2018qnx}, so the verdicts use the evidences themselves. If the prior odds were instead set among detectable signals, each evidence would be divided by the fraction of its prior that would be detected~\cite{Thrane:2018qnx,Mandel:2018mve}. As a sensitivity check that enters no verdict, we approximate detection by an optimal network SNR of at least 6 and recompute each Bayes factor with both priors restricted to such sources, from the saved posteriors and prior draws, and in the simulations also for SNR thresholds of 7 and 8. Each log-evidence then changes by the logarithm of the ratio of the posterior and prior fractions above that SNR, which divides the evidence by its detectable fraction when the whole posterior lies above that SNR.

\subsection{The event SSM200308}

We analyse the public 4-kHz strain data~\cite{KAGRA:2023pio} of the two LIGO detectors and Virgo around SSM200308 in a 1024-s segment that ends about 2\,s after the trigger time of the search, GPS 1267725971.02~\cite{LVK:2022ydq}, from 25 to 1600\,Hz, below the maximum usable frequency of the 4-kHz data, about 1700\,Hz, where the anti-aliasing filter rolls off~\cite{KAGRA:2023pio}. We estimate the noise power spectral density (PSD) of each detector with the median-average method~\cite{Allen:2005fk} used by bilby\_pipe~\cite{Romero-Shaw:2020owr}, from half-overlapping 128-s segments, Tukey windowed (flat, with cosine tapers of 0.4\,s at both ends), and interpolate it to the frequency resolution of the analysed segment. The segments are taken from the 3.4\,h of data around the event that pass the DATA, CBC\_CAT1 and CBC\_CAT2 data-quality checks, outside the analysed segment (172, 170 and 172 segments for Hanford, Livingston and Virgo), after loud glitches are gated with GWpy~\cite{Macleod:2021goi}. We chose the segment length on off-source data alone, as the one that whitens clean off-source stretches best~\cite{Chatziioannou:2019zvs}, because a PSD averaged over few segments carries an uncertainty that the likelihood ignores~\cite{Talbot:2020auc}. Before the Fourier transform the data are high-passed at 15\,Hz with an eighth-order Butterworth filter applied forward and backward, and the analysed segment is Tukey windowed with 0.4-s tapers. Inside the analysed segment, an excess-power scan of the whitened data in 0.5-s bins and the bands 25--40, 40--60, 60--100, 100--200 and 200--500\,Hz finds one glitch in Hanford, 508\,s before the trigger, and two in Livingston, 848\,s and 389\,s before it, each above 20 times the median power of its band. They are removed by gates that set the data to zero within 1\,s of each glitch, with a 0.5-s taper. We check the PSDs by whitening the analysed segment~\cite{Chatziioannou:2019zvs}. As one of the checks of Sec.~II~D, every Bayes factor is also computed with the PSDs rescaled, band by band between 25 and 1600\,Hz, to the whitened noise power of the analysed segment: the Livingston PSD in every band, and the Hanford and Virgo PSDs in the bands where three times the standard deviation of the whitened power over clean off-source stretches exceeds 0.10. The chirp-mass prior (Table~\ref{tab:pri}) is twice as wide as in the earlier analyses of this candidate~\cite{Prunier:2023uoo,Crescimbeni:2024qrq}, and the distance is sampled. The uncertainty of the detector calibration is sampled together with the source parameters, as in Ref.~\cite{LIGOScientific:2025zdk}. Each detector has a cubic-spline model of the amplitude and phase corrections~\cite{LIGO-T1400682} with 10 nodes spaced logarithmically from 25 to 1600\,Hz, and the node values have Gaussian priors from the public calibration envelopes~\cite{LIGO-T2100313,Sun:2021qcg,VIRGO:2021kfv}. As in Ref.~\cite{LIGOScientific:2025zdk}, the LIGO envelopes describe correction factors of the data and the Virgo envelope their inverse. For every run that enters a verdict, we also compute the likelihood without the multibanding approximation, with the calibration model, at no fewer than 200 posterior samples~\cite{Morisaki:2021ngj}, and the run counts only if the two differ by less than 0.05 at every sample and by less than 0.01 on average.

Table~\ref{tab:hyp} lists the hypotheses analysed on SSM200308 and the four comparisons made between them, two of them in the spin test. Each hypothesis is analysed with and without the gates and with two seeds. One further run of the NS hypothesis with $|\chi_i|\le0.05$, on the gated data, serves the consistency test in Sec.~II~D. The bound 0.7 is about the largest spin of a uniformly rotating NS above about 1\,$M_\odot$~\cite{Lo:2010bj}. The spins of sub-solar NSs are unknown, so this bound gives the NS hypothesis a spin freedom comparable to that of PBHs with $|\chi_i|\le0.9$. For the cross-check with equal spin bounds (Table~\ref{tab:hyp}), the evidence of PBHs with $|\chi_i|\le0.7$ is obtained by reweighting the PBH runs with $|\chi_i|\le0.9$~\cite{Thrane:2018qnx}, or from separate runs if the reweighting is not valid (Sec.~II~D). The spin test asks whether PBHs with $|\chi_i|\le0.9$ are strongly preferred, by the rule of Sec.~II~D. The noise test below asks how often detector noise alone produces such a preference for high spins. As sensitivity checks that enter no verdict, we compute the Bayes factors with both priors restricted to sources whose optimal network SNR is at least 6, and the change of the evidence when the rotation of the Earth during the signal is included, from 800 posterior samples reweighted with a likelihood whose antenna patterns and time delays are evaluated when the signal passes each frequency. Both are reported only if they meet the conditions of the reweighting checks of Sec.~II~D.

The noise test asks how often detector noise turns a slowly spinning PBH signal into a preference for high spins as strong as the observed one. It adds a signal of the PBH hypothesis with $|\chi_i|\le0.05$, at the parameters that maximise its phase-marginalised likelihood on the gated data, with zero phase and without calibration corrections, found by direct maximisation and fixed before the noise runs, to 50 realisations of Gaussian noise drawn from the event's PSDs and to the 9 stretches of 1024\,s within the 3.4\,h of data around the event, outside the analysed segment, that pass the three data-quality checks, each with its own PSDs and gates. The test is therefore conditional on this signal, which it treats as the true one. The noise is gated as on the event data, and the signal is added after the gating, so it is itself not gated. The gates contain 0.03\,\% of its SNR$^2$ on the event data and at most 0.72\,\% in the real-data stretches. Each realisation is analysed once with each of the two PBH hypotheses, $|\chi_i|\le0.05$ and $|\chi_i|\le0.9$, and the signal without noise is analysed in the same way, as a reference. The runs use 250 live points instead of 1000; the other sampler settings and the walk test are those of Sec.~II~C. The event data are analysed in the same way, twice with each hypothesis, with different seeds. The sampling error of a run thus enters the observed Bayes factor and the simulated ones alike, as in the background method of Ref.~\cite{Agathos:2013upa}. The number of Gaussian realisations in which the Bayes factor of PBHs with $|\chi_i|\le0.9$ over PBHs with $|\chi_i|\le0.05$ is at least as large as on the event data, plus one, divided by 51, is the Monte Carlo $p$ value~\cite{Phipson:2010}. The two runs per hypothesis on the event data give four observed values; we quote the largest of their four $p$ values, with their spread. A realisation without a valid result, because a run failed twice or did not finish within the computing time fixed in advance, counts as exceeding the observed value; we also give $p$ with these realisations counted as not exceeding. We also give the one-sided 95\,\% Clopper--Pearson upper limit~\cite{Clopper:1934sws} on the probability that Gaussian noise gives a Bayes factor at least this large. The real-data stretches are reported separately, and the noise test enters no verdict. Its runs, and the observed value they are compared with, use the relative-binning likelihood~\cite{Zackay:2018qdy,Krishna:2023bug}, marginalised over distance and phase, and do not include the calibration uncertainty. Its log-likelihood differs from the multibanded one by less than 0.001 at the injected signal and by at most 0.31 at 200 posterior points of each of the four runs on the event data; reweighting these points to the multibanded likelihood changes each log-evidence by less than 0.01. Beside it we give the observed value of the main analysis, with 1000 live points and the calibration uncertainty.

\subsection{The event S251112cm, analysis fixed in advance}

The LIGO-Virgo-KAGRA network issued a public alert for the sub-solar-mass candidate S251112cm~\cite{GraceDB:S251112cm}, with a false-alarm rate of about one per four years and a distance of 93\,$\pm$\,27\,Mpc~\cite{GCN42650,GCN42690}. Its strain data become public on 16 December 2026~\cite{LVK:M2300059}. We fixed its analysis before that date, and the code is public with this paper. The analysis follows that of SSM200308, with the settings of Tables~\ref{tab:set} and~\ref{tab:pri}, and the Appendix gives the rules that differ. The chirp mass is first located with PBHs with $|\chi_i|\le0.9$ and NSs with $|\chi_i|\le0.5$, in six overlapping windows that cover 0.1--0.9\,$M_\odot$, with 500 live points. This search enters no verdict. For each hypothesis, the best window and every window whose largest log-likelihood ratio is at most 1 below it are selected. The selected windows are analysed again with both hypotheses, two new seeds and 1000 live points. Each hypothesis then gives a chirp-mass window around its samples, and the second-stage prior covers both. The Appendix fixes what happens when these runs disagree, when a posterior reaches the edge of its prior, and when the second stage misses the best point of the first stage. A detector is used only if the analysed segment passes the DATA and CBC\_CAT1 data-quality checks of the open data~\cite{KAGRA:2023pio}, and data that fail the CBC\_CAT2 check are gated in all analyses. The verdicts with and without the glitch gates must favour the same hypothesis, and the weaker one is reported (Sec.~II~D). If no glitch is found, the analysis is run without gates only. A glitch gate on the end of the signal, where the tides act, therefore cannot by itself decide which hypothesis is favoured. This does not hold for a CBC\_CAT2 gate, so the share of the squared SNR of the signal inside every gate is reported with the verdict. If the glitch gates remove more than 1\,\% of it, only the analysis without them counts. The decisive comparison is the NS hypothesis against the PBH hypothesis, both with $|\chi_i|\le0.05$. The PBH evidence with $|\chi_i|\le0.05$ is also obtained by reweighting the runs with $|\chi_i|\le0.9$, which also serves the consistency test of Sec.~II~D, and this comparison is one of the checks of the verdict. Beside it we report NSs with $|\chi_i|\le0.5$ against the same PBH hypothesis, and the share of the NS posterior below 0.10\,$M_\odot$, where the interpolation of the EOS table is least accurate (Sec.~II~A). The spin test asks whether PBHs with $|\chi_i|\le0.9$ are strongly preferred over both slowly spinning hypotheses. If they are, with and without the glitch gates and with every valid check, both slowly spinning hypotheses are disfavoured against PBHs with $|\chi_i|\le0.9$. If a check reverses one of these comparisons, the outcome is inconclusive. When both are disfavoured, we repeat the noise test of Sec.~II~F with 99 Gaussian realisations and with every stretch of real data of the same length within 12\,h of the event that passes the three checks, with 1000 live points, the multibanded likelihood and the calibration uncertainty sampled in every run. Here the signal is added before the gates are found, and the observed value is that of the main analysis, from the mean evidences of its repeated runs. The verdict follows the rule of Sec.~II~D, with the additions above and two more. For segments longer than 1024\,s, the rotation of the Earth during the signal is one of the checks. A run that fails the full-grid test of Sec.~II~F still counts if its evidence is corrected to the full grid by a valid reweighting.

\section{Decision map and detector noise}

\textbf{Decision map.} In zero-noise data and at an optimal network SNR of 9, every signal of the four binaries with chirp masses up to 0.425\,$M_\odot$ receives a strong verdict for the true hypothesis (Table~IV and Fig.~1): NS signals of every injected EOS, the median-EOS signal also when the NS hypothesis allows spins up to 0.5, and PBH signals. For heavier binaries the Bayes factor for NSs falls, for the median EOS from $\ln\mathcal{B}=6.95\pm0.20$ for 0.4\,+\,0.3\,$M_\odot$ to $1.75\pm0.20$ and $1.93\pm0.20$ for the two heaviest binaries. Heavier stars are far less deformable, so at any given frequency the tides change the phase less. The two EOSs with almost the median $\Lambda(0.5\,M_\odot)$ give nearly the same $\ln\mathcal{B}$ as the median EOS in each of their eight binaries, with every difference from the median-EOS value smaller than twice the combined numerical error. Their radii at 0.3\,$M_\odot$ are 12.51 and 13.49\,km, against 12.43\,km for the median EOS. With spins up to 0.05 in both hypotheses, strong verdicts reach a chirp mass of 0.522\,$M_\odot$ for the median and stiff EOSs, although at 0.6\,+\,0.6\,$M_\odot$ the median EOS passes only narrowly ($3.44\pm0.20$) and the verdicts for the two EOSs with almost the median $\Lambda(0.5\,M_\odot)$ are marginal ($3.29\pm0.20$ and $3.28\pm0.20$). For the soft EOS, whose stars are the least deformable, strong verdicts reach only 0.425\,$M_\odot$. Allowing NS spins up to 0.5 lowers $\ln\mathcal{B}$ in every binary, for 0.5\,+\,0.5\,$M_\odot$ from $4.61\pm0.20$ to a marginal $3.36\pm0.20$; since the non-spinning signal is fitted exactly under either bound, this loss is the Occam penalty of the wider prior. PBH signals receive a strong verdict in seven binaries. In zero-noise data, no value favours the wrong hypothesis, and for the two heaviest binaries no signal reaches a strong verdict.

\setcounter{table}{3}
\begin{table*}
\caption{Bayes factors in simulated zero-noise data. The binaries, in order of source-frame chirp mass, are injected with an optimal network SNR of 9 as non-spinning NS signals with the soft, median and stiff EOSs, at the 5th percentile, median and 95th percentile of $\Lambda(0.5\,M_\odot)$, and as a non-spinning PBH signal. The last five columns give $\ln\mathcal{B}$ of the true hypothesis over the other one; both hypotheses allow $|\chi_i|\le0.05$ unless the column states otherwise. The end frequency is where the median-EOS NS signal ends. The results for the two EOSs whose $\Lambda(0.5\,M_\odot)$ lies within 2\,\% of the median are summarised in the text.}\label{tab:map}
\setlength{\tabcolsep}{5pt}
\begin{tabular}{lccccccc}
\hline\hline
Component & Chirp & End frequency, & \multicolumn{4}{c}{Neutron-star signal} & Primordial-\\
masses & mass & median EOS & Soft EOS & Median EOS & Stiff EOS & \parbox[t]{0.16\textwidth}{\centering Median EOS, spins up to 0.5 in the neutron-star hypothesis} & black-hole signal \\
($M_\odot$) & ($M_\odot$) & (Hz) & & & & & \\
\hline
0.4+0.3 & 0.301 & 467 & $5.16\pm0.21$ & $6.95\pm0.20$ & $7.67\pm0.20$ & $5.66\pm0.21$ & $10.50\pm0.21$ \\
0.5+0.3 & 0.335 & 460 & $4.70\pm0.20$ & $6.40\pm0.20$ & $6.64\pm0.20$ & $5.43\pm0.21$ & $6.52\pm0.21$ \\
0.4+0.4 & 0.348 & 580 & $3.83\pm0.20$ & $5.76\pm0.20$ & $6.41\pm0.20$ & $4.75\pm0.20$ & $10.12\pm0.21$ \\
0.6+0.4 & 0.425 & 562 & $3.79\pm0.20$ & $4.75\pm0.20$ & $5.15\pm0.20$ & $3.79\pm0.20$ & $5.17\pm0.20$ \\
0.5+0.5 & 0.435 & 657 & $2.47\pm0.20$ & $4.61\pm0.20$ & $4.98\pm0.20$ & $3.36\pm0.20$ & $7.12\pm0.20$ \\
0.8+0.4 & 0.487 & 554 & $2.76\pm0.20$ & $3.52\pm0.20$ & $3.78\pm0.20$ & $3.10\pm0.20$ & $2.52\pm0.20$ \\
0.7+0.5 & 0.514 & 640 & $2.71\pm0.20$ & $3.94\pm0.20$ & $3.80\pm0.20$ & $2.79\pm0.20$ & $3.90\pm0.20$ \\
0.6+0.6 & 0.522 & 719 & $1.53\pm0.20$ & $3.44\pm0.20$ & $3.73\pm0.20$ & $2.24\pm0.20$ & $5.69\pm0.20$ \\
0.8+0.8 & 0.696 & 817 & $1.06\pm0.20$ & $1.75\pm0.20$ & $2.12\pm0.20$ & $0.50\pm0.20$ & $3.12\pm0.20$ \\
1.0+0.7 & 0.726 & 750 & $1.43\pm0.20$ & $1.93\pm0.20$ & $2.00\pm0.20$ & $0.99\pm0.20$ & $1.20\pm0.20$ \\
\hline\hline
\end{tabular}
\end{table*}

\begin{figure*}[!tp]
\includegraphics[width=\textwidth]{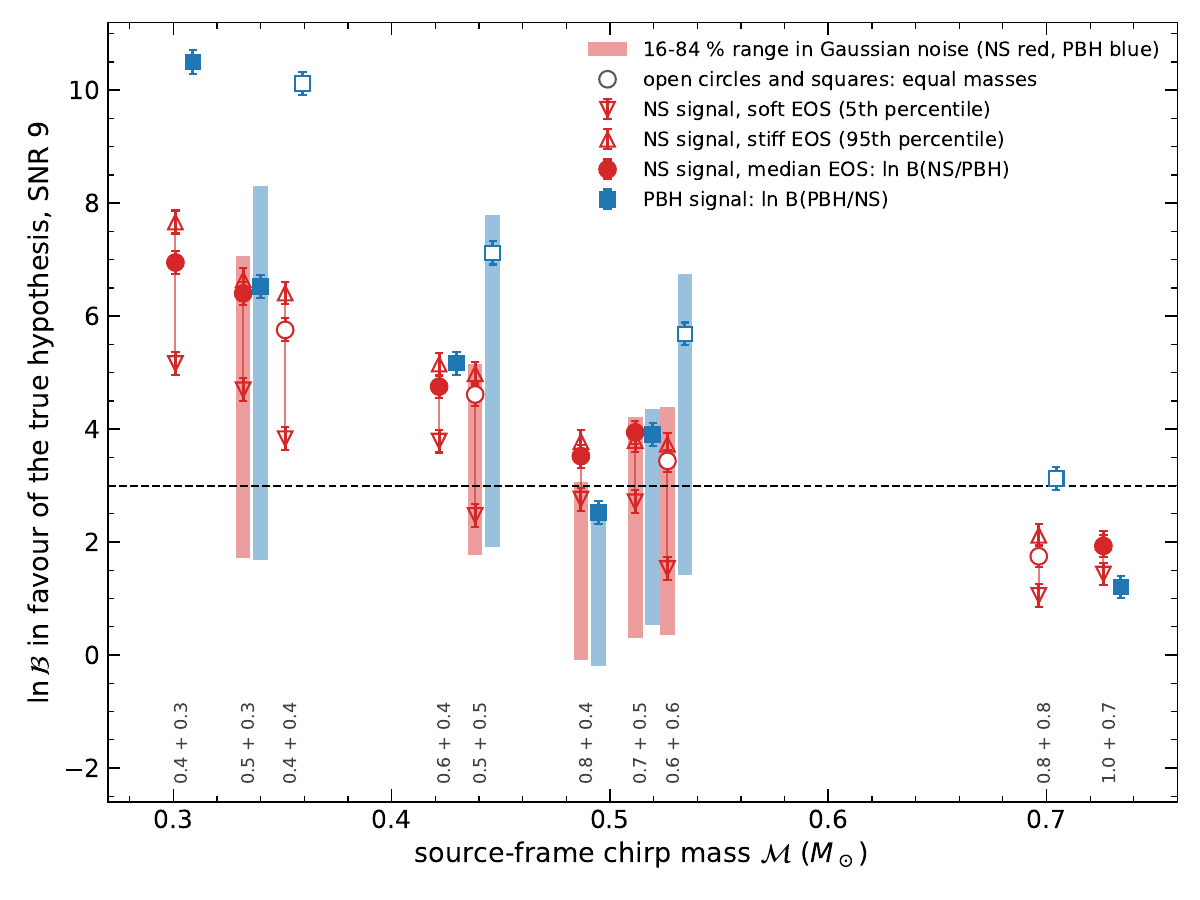}
\caption{Bayes factors of Table~IV against the source-frame chirp mass. Each point is $\ln\mathcal{B}$ of the true hypothesis over the other one in zero-noise data at an optimal network SNR of 9. Both hypotheses allow $|\chi_i|\le0.05$. The shaded bars show the 16th to 84th percentile range of $\ln\mathcal{B}$ over the Gaussian-noise realisations of Table~V for the median-EOS NS signal and the PBH signal. The dashed line marks $\ln\mathcal{B}=3$.}
\label{fig:map}
\end{figure*}

Figure~1 shows the Bayes factors of Table~IV with $|\chi_i|\le0.05$ against the chirp mass. The shaded bars show how much Gaussian noise moves $\ln\mathcal{B}$. In nine of the ten cases the bar reaches across the dashed line at $\ln\mathcal{B}=3$. In all ten cases Table~V has realisations on both sides of $\ln\mathcal{B}=3$, so the verdict in noise depends on the realisation. Table~V gives the fractions of realisations with $\ln\mathcal{B}>3$ and with $\ln\mathcal{B}<0$.

As a sensitivity check that enters no verdict, we restrict both priors to sources with an optimal network SNR of at least 6. With these priors we recompute the 50 Bayes factors of Table~IV and the 16 of the two EOSs with almost the median $\Lambda(0.5\,M_\odot)$. The changes lie between $-0.011\pm0.009$ and $0.468\pm0.009$, with a median of $0.098$. The largest change is for the stiff-EOS NS signal of 0.4\,+\,0.3\,$M_\odot$. No central value of $\ln\mathcal{B}$ crosses 3 or changes sign. We repeat the check for SNR thresholds of 7 and 8. The change grows with the threshold in every comparison. At 7 the changes lie between $0.039\pm0.009$ and $1.047\pm0.010$, with a median of $0.272$. At 8 they lie between $0.152\pm0.010$ and $1.944\pm0.012$, with a median of $0.602$. The largest change is again for the same signal. At 7 one central value rises above 3: the median-EOS signal of 0.7\,+\,0.5\,$M_\odot$ with NS spins up to 0.5. At 8 three more rise above 3: the soft-EOS signals of 0.5\,+\,0.5, 0.8\,+\,0.4 and 0.7\,+\,0.5\,$M_\odot$. No value changes sign. Under the decision rule of Sec.~II~D the restricted values would change one verdict at a threshold of 6, five at 7 and seven at 8. Each of these changes is one step toward the true hypothesis.

\begin{figure*}[!tp]
\includegraphics[width=\textwidth]{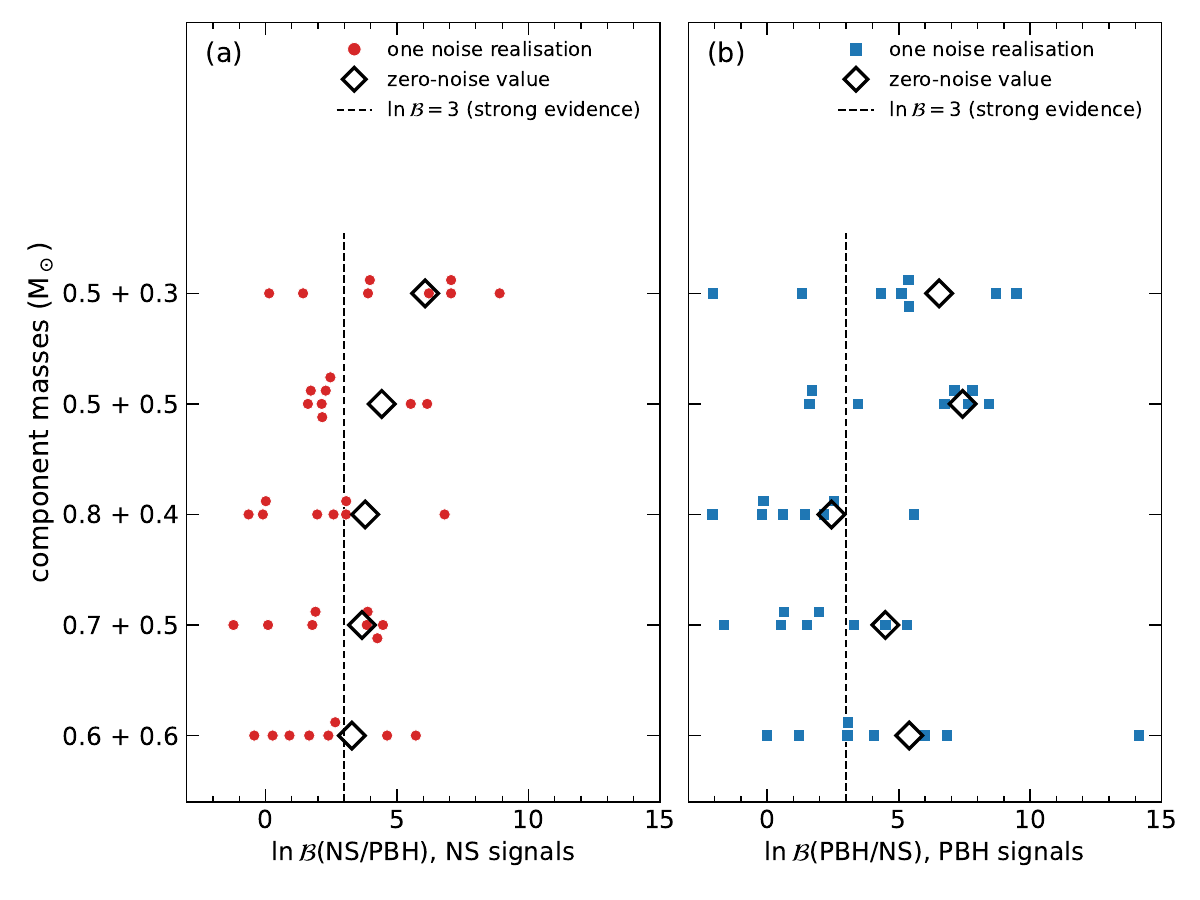}
\caption{Bayes factors in Gaussian noise for the five binaries of Table~V. Each dot or square is one noise realisation. Each diamond is the value in zero-noise data. Panel (a) shows the median-EOS NS signal and panel (b) the PBH signal. The dashed line marks $\ln\mathcal{B}=3$.}
\label{fig:noise}
\end{figure*}

Figure~2 and Table~V show the Bayes factors in Gaussian noise. Noise lowers $\ln\mathcal{B}$ on average. The mean shift from the zero-noise value is negative for every signal, between $-2.48\pm0.83$ and $-0.61\pm1.57$. For NS signals the number of realisations with $\ln\mathcal{B}>3$ falls from six of eight at 0.5\,+\,0.3\,$M_\odot$ to between two and four of eight for the heavier binaries. For PBH signals it is six of eight at 0.5\,+\,0.3, 0.5\,+\,0.5 and 0.6\,+\,0.6\,$M_\odot$, three at 0.7\,+\,0.5\,$M_\odot$ and one at 0.8\,+\,0.4\,$M_\odot$. By the full rule of Sec.~II~D, which also takes the error into account, 34 of the 80 realisations give a strong verdict for the true hypothesis, against 39 with $\ln\mathcal{B}>3$. A value below 0 favours the wrong hypothesis. It occurs in up to three of eight realisations, for the PBH signal of 0.8\,+\,0.4\,$M_\odot$. No realisation gives a value below $-3$, so none gives a strong verdict for the wrong hypothesis; the lowest value is $-2.08$, for the same signal. The zero-noise values of the noise maps agree with those of the decision map. Each of the 20 log-evidences lies within three times its combined error of that of the same signal and hypothesis in the decision map, and the mean difference is $-0.02$, within its limit of 0.14. Restricting both priors to sources with an optimal network SNR of at least 6 changes the mean $\ln\mathcal{B}$ of a signal by $-0.04$ to $+0.16$. For SNR thresholds of 6, 7 and 8 the number of realisations with $\ln\mathcal{B}>3$ stays the same.

We also count how often the injected value lies inside the 90\,\% credible interval of the recovery by the true hypothesis (Sec.~II~E). In the 66 recoveries of the decision map, without noise, the injected value lies inside the interval in all 66 for the chirp mass, both spins, the inclination and the coalescence time. It lies inside in 62 for the mass ratio and in 60 for the polarisation angle. In the 80 recoveries of the noise maps it lies inside in 79 for the chirp mass, 77 for the mass ratio, 80 for both spins and the inclination, 69 for the polarisation angle and 76 for the coalescence time. The two-sided test of Sec.~II~E therefore fails for the chirp mass, both spins and the inclination, and without noise also for the coalescence time. Every failure comes from too many covered recoveries. No parameter is covered too rarely. Without noise a covered fraction near 1 is expected. In noise the data hardly measure the spins, and they were injected at zero, where their prior is highest.

\setcounter{table}{4}
\begin{table*}[!tp]
\caption{Bayes factors in Gaussian noise. Each signal is analysed in 8 realisations of Gaussian noise at an optimal network SNR of 9. Both hypotheses allow $|\chi_i|\le0.05$. $\ln\mathcal{B}$ is that of the true hypothesis over the other one. The intervals are two-sided 95\,\% Clopper--Pearson intervals, rounded outward to whole per cent. The zero-noise value is that of the relative-binning runs, from which the shift is measured; Table~IV gives the multibanded value. The last column gives the mean change of $\ln\mathcal{B}$ when both priors are restricted to sources with an optimal network SNR of at least 6.}
\footnotesize\setlength{\tabcolsep}{3pt}
\begin{tabular}{llcccccccc}
\hline\hline
Component & Chirp & Signal & Zero-noise & Median & \multicolumn{2}{c}{Realisations (95\,\% interval, \%)} & Realisations & Mean shift & Change with \\
masses ($M_\odot$) & mass ($M_\odot$) & & $\ln\mathcal{B}$ & $\ln\mathcal{B}$ & with $\ln\mathcal{B}>3$ & with $\ln\mathcal{B}<0$ & below the zero- & of $\ln\mathcal{B}$ & the SNR $\ge6$ \\
 & & & & & & & noise value & & prior \\
\hline
0.5+0.3 & 0.335 & NS & $6.07$ & $5.09$ & 6 (34--97) & 0 (0--37) & 4 & $-1.24\pm1.09$ & $+0.16\pm0.03$ \\
0.5+0.3 & 0.335 & PBH & $6.54$ & $5.24$ & 6 (34--97) & 1 (0--53) & 6 & $-1.84\pm1.33$ & $-0.02\pm0.07$ \\
0.5+0.5 & 0.435 & NS & $4.42$ & $2.22$ & 2 (3--66) & 0 (0--37) & 6 & $-1.41\pm0.66$ & $+0.09\pm0.03$ \\
0.5+0.5 & 0.435 & PBH & $7.43$ & $6.93$ & 6 (34--97) & 0 (0--37) & 5 & $-1.87\pm1.02$ & $+0.03\pm0.03$ \\
0.8+0.4 & 0.487 & NS & $3.79$ & $2.28$ & 3 (8--76) & 2 (3--66) & 7 & $-1.69\pm0.88$ & $+0.04\pm0.02$ \\
0.8+0.4 & 0.487 & PBH & $2.45$ & $1.02$ & 1 (0--53) & 3 (8--76) & 6 & $-1.21\pm0.83$ & $-0.04\pm0.01$ \\
0.7+0.5 & 0.514 & NS & $3.67$ & $2.88$ & 4 (15--85) & 1 (0--53) & 4 & $-1.30\pm0.77$ & $+0.06\pm0.02$ \\
0.7+0.5 & 0.514 & PBH & $4.49$ & $1.73$ & 3 (8--76) & 1 (0--53) & 6 & $-2.48\pm0.83$ & $+0.04\pm0.03$ \\
0.6+0.6 & 0.522 & NS & $3.28$ & $2.03$ & 2 (3--66) & 1 (0--53) & 6 & $-1.06\pm0.77$ & $+0.06\pm0.01$ \\
0.6+0.6 & 0.522 & PBH & $5.40$ & $3.56$ & 6 (34--97) & 1 (0--53) & 5 & $-0.61\pm1.57$ & $+0.08\pm0.08$ \\
\hline\hline
\end{tabular}
\par\smallskip\raggedright\noindent{\footnotesize In one realisation of the PBH signal of 0.5\,+\,0.3\,$M_\odot$ the relative-binning run of the NS hypothesis failed the reweighting check of Sec.~II~C. A run on the same data with the multibanded likelihood, fixed in advance, replaces it. The error of the last column is the error of the mean over the realisations. The Monte Carlo error of the prior fractions is common to a row and at most 0.009.}
\end{table*}

\section{SSM200308}

On the data of SSM200308 all four verdicts are inconclusive (Table~\ref{tab:hyp}), although $\ln\mathcal{B}$ favours PBHs with $|\chi_i|\le0.9$ over both other hypotheses by about 7. It favours them over PBHs with $|\chi_i|\le0.05$ by $7.112\pm0.107$ with the gates and $7.206\pm0.116$ without them, and over NSs with $|\chi_i|\le0.7$ by $7.089\pm0.108$ and $7.127\pm0.127$. In the cross-check with the same spin bound of 0.7 for both, $\ln\mathcal{B}$ favours PBHs over NSs by $6.609\pm0.097$ and $6.639\pm0.115$. Between NSs with $|\chi_i|\le0.7$ and PBHs with $|\chi_i|\le0.05$, $\ln\mathcal{B}$ is close to zero: $0.023\pm0.089$ with the gates and $0.079\pm0.115$ without them. The preference for high spins is consistent with the effective spin of about 0.4 found in earlier analyses~\cite{Prunier:2023uoo,Crescimbeni:2024qrq,Christensen:2026qfx}. Ref.~\cite{Crescimbeni:2024qrq} found NSs that follow the Love--Q relation disfavoured against spinning black holes by $\ln\mathcal{B}$ of 6.2 to 6.9, similar to our values, with free tidal deformabilities in its NS model. NSs with black-hole quadrupoles fitted as well as the black holes, and the authors concluded that the O3 sensitivity was insufficient to distinguish the models confidently. Whether noise alone can produce the preference for high spins is the question of the noise test below.

The verdicts are inconclusive because of a consistency test that is part of the decision rule of Sec.~II~D. It computes the evidence with the narrow spin prior in two ways, directly and by reweighting the run with the wide spin prior, and the two estimates must agree within their errors. The test failed on the first runs. As the rule of Sec.~II~D prescribes, the six hypotheses in the failing pairs therefore received further seeds once, up to four runs each and 26 runs in all; the six count the analyses with and without the gates separately. With all runs, the test can be made in six pairs, where the two estimates differ by 0.11 to 0.53. These differences are small compared with the preference of about 7 for PBHs with $|\chi_i|\le0.9$, but taken together they exceed their errors: their chi-square is 23.27 for six degrees of freedom ($p=0.0007$). The six hypotheses therefore stay unresolved, and the rule allows no further runs. Every comparison uses at least one of them, so by this rule all four verdicts are inconclusive. The noise test below enters none of these verdicts.

The other checks of Sec.~II~D are valid. They keep the preference for PBHs with $|\chi_i|\le0.9$ and leave $\ln\mathcal{B}$ between NSs with $|\chi_i|\le0.7$ and PBHs with $|\chi_i|\le0.05$ near zero, but they cannot resolve the consistency test. Over these checks, $\ln\mathcal{B}$ of PBHs with $|\chi_i|\le0.9$ over the other two hypotheses lies between 6.063 and 7.244, and that of NSs with $|\chi_i|\le0.7$ against PBHs with $|\chi_i|\le0.05$ between $-0.037$ and 0.102. Rescaling $\kappa$ to the Hartle--Thorne values changes $\ln\mathcal{B}$ by less than 0.01, and changing the end of the NS signal, its tidal phase or the band by less than 0.05. Rescaling the PSDs changes it the most: it lowers the preference for high spins without the gates from 7.21 to 6.06. All 26 runs pass the walk test of Sec.~II~C, every run that enters a verdict passes the full-grid test of Sec.~II~F, and the runs of each hypothesis agree within their errors. Without the weight condition of Sec.~II~D the same six hypotheses would be unresolved. Including the rotation of the Earth changes the log-evidence of each run by at most 0.054 and each $\ln\mathcal{B}$ by less than 0.05. The check with both priors restricted to an optimal network SNR of at least 6 is not valid here. For three of the runs used in the comparisons, the fraction of posterior samples above this SNR, computed separately from the two halves of the samples, differs by 0.067 to 0.095 in its logarithm, more than the limit of 0.05.

\begin{figure*}[!tp]
\includegraphics[width=\textwidth]{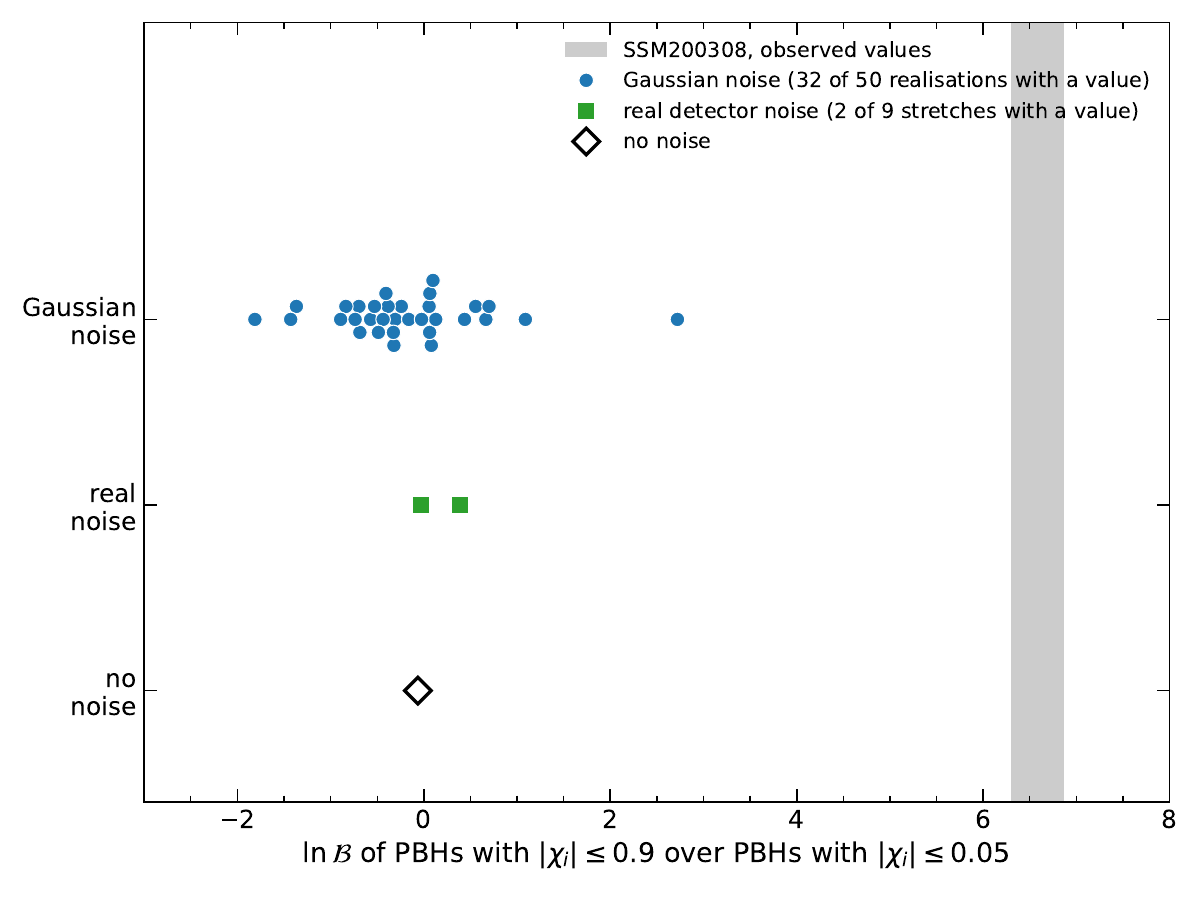}
\caption{Noise test of the spin preference of SSM200308. Each point is $\ln\mathcal{B}$ of PBHs with $|\chi_i|\le0.9$ over PBHs with $|\chi_i|\le0.05$ for the slowly spinning PBH signal of Sec.~II~F. The rows show this signal in Gaussian noise, in real detector noise from around the event, and without noise. The grey band marks the four observed values on the event data, analysed in the same way as the realisations.}
\label{fig:nt}
\end{figure*}

\textbf{Noise test.} Of the 50 realisations of Gaussian noise, 32 gave a valid Bayes factor between the two PBH hypotheses within the computing time fixed in advance. In none of them was $\ln\mathcal{B}$ of PBHs with $|\chi_i|\le0.9$ over PBHs with $|\chi_i|\le0.05$ as large as on the event data (Fig.~3), where the four observed values lie between 6.30 and 6.87 (7.11 with the gates and 7.21 without them in the main analysis, with 1000 live points and the calibration uncertainty). Counting the 18 realisations without a valid result as exceeding the observed value, as fixed in Sec.~II~F, gives $p=0.37$ for each of the four observed values, with a one-sided 95\,\% Clopper--Pearson upper limit of 0.49. Counting them as not exceeding would give $p=0.02$. The signal without noise gives $\ln\mathcal{B}=-0.06$, and the two real-data stretches with a valid result give $-0.03$ and 0.39; the other seven have no valid value. No realisation with a valid result comes near the observed preference for high spins: the largest value is 2.72, more than 3.5 below the smallest observed value. The 18 realisations without a valid result leave $p$ between 0.02 and 0.37. The noise test enters neither the SSM200308 verdicts nor the decision and noise maps.

\section{Discussion}

Our results show what a single verdict near the detection threshold can tell. In our noise maps a strong verdict always favoured the true hypothesis: none of the 80 realisations gives a strong verdict for the wrong hypothesis. A strong verdict is, however, often not reached, even when the signal would give one without noise. For 0.5\,+\,0.3\,$M_\odot$, where the zero-noise value is above 6, two of eight realisations stay below 3. At an SNR of 9 a verdict short of strong is therefore common, whether the source is made of NSs or of PBHs.

Earlier forecasts of this test mostly assume higher SNRs. For binaries like SSM200308, Ref.~\cite{Crescimbeni:2024qrq} expects $\ln\mathcal{B}$ of about 7 at an SNR of 15. We find similar values already at an SNR of 9, from 5.8 to 10.1 for median-EOS NS and PBH signals of similar chirp mass. Several differences can contribute. We fix the tides by the EOS posterior, which Ref.~\cite{Crescimbeni:2024qrq} expects to give stronger constraints than its free tidal deformabilities, and our spin bound is 0.05 instead of its 0.9; wider spin bounds lower $\ln\mathcal{B}$ (Table~IV). The forecasts of Refs.~\cite{Crescimbeni:2024cwh,Golomb:2024mmt} use data without noise. Our noise maps show that the verdict depends on the realisation, as Ref.~\cite{Crescimbeni:2024cwh} anticipated for borderline cases, and that noise lowers $\ln\mathcal{B}$ on average.

The details of the NS model near the end of the signal change no verdict. Adding the dynamical tide of the fundamental mode~\cite{Schmidt:2019wrl} to the median-EOS NS signals of the five noise-map binaries, without noise, changes $\ln\mathcal{B}$ by at most 0.38, less than twice the numerical error of the difference. Rescaling $\kappa$ to the Hartle--Thorne values changes $\ln\mathcal{B}$ in the decision map by at most 0.04. On SSM200308, changing the end of the NS signal, its tidal phase or the band changes each $\ln\mathcal{B}$ by less than 0.05. None of these changes a verdict.

\section{Conclusions}

At an SNR of 9 in zero-noise data, every signal up to a chirp mass of 0.425\,$M_\odot$ receives a strong verdict for the true hypothesis; NS signals of the median and stiff EOSs do so up to 0.522\,$M_\odot$ when both hypotheses allow spins up to 0.05, and PBH signals in seven of the ten binaries. Detector noise lowers $\ln\mathcal{B}$ on average and makes the verdict depend on the realisation, but in our 80 realisations it never produced a strong verdict for the wrong hypothesis. On SSM200308 all four verdicts are inconclusive. $\ln\mathcal{B}$ favours PBHs with spins up to 0.9 by about 7, in line with the high effective spin found before, but the hypotheses behind it stay unresolved under our consistency test. In the noise test no realisation with a valid result reaches the observed value, but 18 of the 50 Gaussian realisations have no valid result, so its $p$ value lies between 0.02 and 0.37. The analysis of S251112cm is fixed in the Appendix before its data are released.

\appendix*
\section{The S251112cm analysis step by step}
The chirp mass is located from the data in a first stage. The detector-frame range 0.1--0.9 $M_\odot$ is divided into six windows, with boundaries at 0.150, 0.227, 0.346, 0.526 and 0.805 $M_\odot$, the chirp masses at which the segment needed for a signal from 40 Hz halves in length. Each window except the last extends 2~\% beyond its upper boundary, so that neighbouring windows overlap. Each window is searched on its own segment with PBHs with $|\chi_i|\le$ 0.9 and NSs with $|\chi_i|\le$ 0.5, each with two random seeds and the distance prior of SSM200308 (5--300 Mpc). The search starts at 40 Hz, and the segments end about 2 s after the trigger and last from 2048 s for the lightest window to 64 s for the heaviest. This search only locates the chirp mass and enters no verdict, so it uses 500 live points. For each window and hypothesis we take the largest log-likelihood ratio against noise found by its two runs. For each hypothesis, the window with its highest value and every window at most 1 below it are selected. The selected windows are analysed again with both hypotheses, two new seeds and 1000 live points. The next three rules apply to each hypothesis separately. Of these runs, only those whose largest log-likelihood ratio is at most 1 below the best of them are used. The chirp-mass window of the hypothesis lies within $\pm$2~\% of the median of their pooled samples, or within ten times their 90~\% half-width (half the range between their 5th and 95th percentiles) if that is larger, but never outside 0.1--0.9 $M_\odot$. If fewer than two runs are used, or if their medians differ by more than the largest of their 90~\% half-widths, two more seeds are run, at most twice. If the runs still disagree, the window is formed from all runs whose largest log-likelihood ratio is at most 1 below the best, and the disagreement is reported. The second-stage prior is uniform in the component masses, with the detector-frame chirp mass spanning the windows of both hypotheses. If more than 1~\% of the samples of a second-stage run lie within 5~\% of the window width from one edge, with each edge counted on its own, the window is doubled about its centre, again within 0.1--0.9 $M_\odot$, and the second stage is repeated once. To check that the second stage has found the signal, its likelihood is evaluated at the best point of the first stage. A second-stage run of PBHs with $|\chi_i|\le$ 0.9 whose largest log-likelihood ratio lies more than 1 below that value is replaced by a run with a new seed, at most twice. If fewer than two runs pass after the replacements, the outcome is inconclusive. The second-stage segment ends about 2 s after the trigger, and its duration is the smallest power of two that is at least 1.25 $\tau$ + 2 s, where $\tau$ is the leading-order (Newtonian) time that a signal at the lowest chirp mass of the window spends above 25 Hz. Higher post-Newtonian orders and spins up to 0.9 lengthen this time by at most 3.4~\%, well within the factor 1.25. The second-stage band is 25--1600 Hz. If the lowest chirp mass of the window is below 0.138 $M_\odot$, this duration would exceed 4096 s. The segment is then 4096 s long, and the lower frequency is raised in steps of 0.5 Hz until 1.25 $\tau$ + 2 s fits. At 0.1 $M_\odot$ it rises to 31 Hz, which gives up about 6~\% of the squared signal-to-noise ratio for the O4 high-sensitivity noise curves~\cite{LIGO-T2000012}.

We estimate the PSD of each detector with the median-average method~\cite{Allen:2005fk} used by bilby\_pipe~\cite{Romero-Shaw:2020owr}, from half-overlapping segments, Tukey windowed (flat, with cosine tapers of 0.4 s at both ends), of the data within 12 h of the event that pass the DATA, CBC\_CAT1 and CBC\_CAT2 checks, outside the analysed segment. Loud glitches in these data are first gated with GWpy~\cite{Macleod:2021goi}. As for SSM200308, the segment length is chosen on off-source data alone, before the analysed segment is looked at. Five methods are compared: segments as long as the analysed segment from all data within 12 h, and 256-s or 128-s segments from all data within 12 h or within 1 h. We use the one that whitens held-out off-source stretches best, among those giving at least 128 segments in every detector~\cite{Chatziioannou:2019zvs}. The PSD is interpolated to the frequency resolution of the analysed segment. A detector is not used if its clean data are too few for every method. Glitches inside the analysed segment are found with the rule used for SSM200308, each flagged 0.5-s bin being gated. Bands whose whitened power in the analysed segment falls outside the range of the held-out stretches, or where that range is wide, are checked with rescaled PSDs (Sec. II~D). The distance prior extends to twice the largest distance at which a face-on binary at the upper chirp mass of the window reaches an optimal network SNR of 6 at the most favourable sky position, rounded up to a multiple of 100 Mpc. Every hypothesis is also run once with twice that bound, as a check that enters no verdict. Without calibration envelopes released with the data, we use conservative envelopes from the published O4 bounds. These are 13.3~\% in amplitude and 10$^\circ$ in phase for the two LIGO detectors~\cite{LIGOScientificCollaborationtheVirgoCollaboration:2026lzf,Capote:2024rmo}, and 3~\% and 40 mrad for Virgo~\cite{VIRGO:2026poi}, with a timing uncertainty of 5~$\mu$s added in quadrature to the Virgo phase, as in Ref.~\cite{VIRGO:2026poi}, which brings it to 64 mrad at 1600 Hz. As in the LIGO-Virgo-KAGRA analyses~\cite{VIRGO:2026poi}, the Virgo data at 49--51 Hz and 149--151 Hz, where its calibration is least certain, are not used.

\begin{acknowledgments}
P.~Thakur acknowledges support from the National Research Foundation of Korea (NRF), funded by the Korean Ministry of Science and ICT (MSIT) under Grant No.~RS-2024-00457037, and from the 2025 Yonsei University Research Fund (Yonsei University Frontier Fellowship for Postdoctoral Researchers). The author acknowledges assistance from AI-based tools (Claude, Anthropic; Codex, \mbox{OpenAI}) with code development and testing, technical checks and the preparation of the manuscript; the author checked all of their output and takes full responsibility for the content of this article. This research has made use of data or software obtained from the Gravitational Wave Open Science Center (gwosc.org), a service of the LIGO Scientific Collaboration, the Virgo Collaboration, and KAGRA. This material is based upon work supported by NSF's LIGO Laboratory which is a major facility fully funded by the National Science Foundation, as well as the Science and Technology Facilities Council (STFC) of the United Kingdom, the Max-Planck-Society (MPS), and the State of Niedersachsen/Germany for support of the construction of Advanced LIGO and construction and operation of the GEO600 detector. Additional support for Advanced LIGO was provided by the Australian Research Council. Virgo is funded, through the European Gravitational Observatory (EGO), by the French Centre National de Recherche Scientifique (CNRS), the Italian Istituto Nazionale di Fisica Nucleare (INFN) and the Dutch Nikhef, with contributions by institutions from Belgium, Germany, Greece, Hungary, Ireland, Japan, Monaco, Poland, Portugal, Spain. KAGRA is supported by Ministry of Education, Culture, Sports, Science and Technology (MEXT), Japan Society for the Promotion of Science (JSPS) in Japan; National Research Foundation (NRF) and Ministry of Science and ICT (MSIT) in Korea; Academia Sinica (AS) and National Science and Technology Council (NSTC) in Taiwan. This work was supported by the National Supercomputing Center at KISTI (KSC-06-2026-CRE-10640), whose NVIDIA Grace (Arm) nodes ran part of the noise maps.
\end{acknowledgments}

\section*{Data availability}
The code, configuration files, EOS table and result files of this work, including the analysis of S251112cm fixed in advance, are available on Zenodo, \url{https://doi.org/10.5281/zenodo.25244638}, and on GitHub, \url{https://github.com/prashantstar123/subsolar-ns-pbh}.

\clearpage
\bibliography{locked_refs_v27}
\end{document}